\documentclass[11pt]{article}

\usepackage[T1]{fontenc}
\usepackage{lmodern}
\usepackage[margin=1in]{geometry}
\usepackage{amsmath,amssymb,amsthm}
\usepackage[round]{natbib}
\usepackage{graphicx}
\usepackage[section]{placeins} %
\usepackage{booktabs}
\usepackage{xurl}
\usepackage{xcolor}
\usepackage[colorlinks,linkcolor=blue,citecolor=blue,urlcolor=magenta]{hyperref}

\theoremstyle{plain}
\newtheorem{theorem}{Theorem}
\newtheorem{proposition}[theorem]{Proposition}
\newtheorem{lemma}[theorem]{Lemma}
\newtheorem{corollary}[theorem]{Corollary}
\theoremstyle{definition}

\title{Combining Confidence Intervals Across Data Sources for Partially Identified Causal Effects}
\author{%
  \begin{tabular}{c@{\hspace{3em}}c}
    Guruvignesh Balaji & Brieuc Lehmann \\
    \normalsize\texttt{guruvignesh.balaji.25@ucl.ac.uk} & \normalsize\texttt{b.lehmann@ucl.ac.uk}
  \end{tabular}\\[1.5ex]
  Department of Statistical Science, University College London%
}
\date{}

\begin{document}

\maketitle

\begin{abstract}
Point identification of a causal effect typically relies on untestable assumptions, such as no unmeasured confounding or exchangeability between a study population and a target population. Relaxing such an assumption through a sensitivity model that bounds the magnitude of the violation yields an identification band for the effect rather than a single value. When two independent studies each provide a band for the same effect, the effect lies in their intersection, which is at least as sharp as either band. We construct confidence intervals for this intersection by combining confidence intervals obtained separately from each study. The simplest combination intersects the two intervals after a \v{S}id\'ak correction, which we show coincides with the intersection-bounds procedure of Chernozhukov, Lee and Rosen (2013; CLR). We also consider convex combinations of the two studies' bounds at each end, each of which remains a valid bound for the intersection. We characterise the convex weight that gives the narrowest interval, and obtain valid inference with estimated convex weights in two ways: by sample splitting, under which the estimated band is consistent without the convex weight converging, and by applying the CLR procedure to convex combinations. In simulations, we find that convex combinations give narrower intervals when the two studies' bounds are close, and that intervals based on CLR are narrower than those based on sample splitting.
\end{abstract}

\medskip
\noindent\textbf{Keywords:} Intersection Bounds, Partial Identification, Sensitivity Analysis, Data Fusion

\section{Introduction}
Point identification of a causal effect typically rests on assumptions that cannot be checked against the observed data. For example, methods that remove confounding in observational studies by adjusting for measured covariates alone rely on the assumption of no unmeasured confounding (NUC). Causal sensitivity analysis explores how conclusions change when such an assumption is relaxed. For NUC, a wide range of methods are available including Rosenbaum's model for matched designs \citep{rosenbaum_sensitivity_1987}, the marginal sensitivity model (MSM) of \citet{tan_distributional_2006}, E-values \citep{ding_sensitivity_2016, vanderweele_sensitivity_2017} and omitted-variable bias bounds \citep{cinelli_making_2020-1, chernozhukov_long_2026}. 
Generalising a trial result to a different target population requires a different assumption, study exchangeability: given covariates, study participation is independent of the potential outcomes \citep{pearl_external_2014, degtiar_review_2023}. 
Sensitivity analyses for departures from this assumption have also been developed \citep{nguyen_sensitivity_2017, nguyen_sensitivity_2018, nie_covariate_2021, dahabreh_sensitivity_2023, bjelac_automatic_2026}. 
In this work, we focus on sensitivity models that bound the magnitude of the violation through a sensitivity parameter, such as the MSM.
Under such models the data identify a set of values compatible with the weaker assumption rather than a single value, and sensitivity analysis becomes a form of partial identification. Instead of a point estimate, the analysis then yields an \emph{identification band} for the causal effect. 

Estimating a band from finite samples adds sampling uncertainty to the identification uncertainty that the band represents. We consider confidence intervals that cover the whole band with a given probability; see \citet{honore_practical_2017} for a review of inference in partially identified models. When each end of the band is a smooth functional of the observed data distribution, such intervals can be built from asymptotically normal estimators of the two ends. Recent work in causal sensitivity analysis provides such estimators, based on Neyman-orthogonal scores that allow the nuisance functions to be estimated flexibly, for Rosenbaum-type models \citep{yadlowsky_bounds_2022}, the marginal sensitivity model \citep{dorn_doubly-validdoubly-sharp_2025}, omitted-variable bias bounds \citep{chernozhukov_long_2026} and, more generally, set-identified linear models \citep{semenova_debiased_2023}. Resampling offers an alternative, such as the percentile bootstrap of \citet{zhao_sensitivity_2019}.

There has been growing interest in combining data from multiple studies to estimate causal effects, often referred to as data fusion. Most of this work targets a point-identified effect and aims to improve efficiency, typically by pairing a randomised trial with a larger observational study; see \citet{colnet_causal_2024} and \citet{lin_data_2024} for reviews. Fusion has received less attention when each study identifies only a band.  When two studies give bands for the same effect in the same target population, their intersection is at least as sharp as either band alone. This can arise when a trial that may violate study exchangeability is combined with an observational study that may violate NUC, or when two observational studies are subject to different degrees of unmeasured confounding and each is analysed under its own sensitivity model. To our knowledge, in the setting where both studies have relaxed ID assumptions, only the first case has been addressed: \citet{yu_using_2026} invert a Fisher combination of the two studies' sensitivity-analysis $p$-values under a matched design, while \citet{lanners_data_2025} develop doubly robust estimators of the resulting bounds.

In this work, we construct confidence intervals for the intersection of the two population bands (target band) by combining confidence intervals obtained separately from each data source. The simplest such combination is the calibrated intersection: construct each study's confidence interval at an adjusted level, for example with a \v{S}id\'ak correction \citep{sidak_rectangular_1967}, and intersect them. For two independent studies, this coincides with the intersection-bounds method of \citet{chernozhukov_intersection_2013} (CLR) without its adaptive inequality-selection step. We also consider convex combinations of the two studies’ bounds, whose convex weights trade the tightness of each bound against the uncertainty in its estimate, with the aim of obtaining valid intervals that are narrower than the calibrated intersection.

Our main contributions are as follows.
\begin{itemize}
  \item We specialise the intersection-bounds framework of CLR to data fusion, treating the two studies' bounds at each end as bounding functions and verifying its conditions for independent samples.
  \item We characterise the oracle convex weight that optimises a confidence-limit criterion. This convex weight pools the two studies when their bounds are close relative to their precision, and selects the tighter bound otherwise.
  \item We obtain asymptotically valid inference with convex weights in two ways: a plug-in estimator for the oracle convex weight with sample splitting, and by applying the CLR procedure to all convex combinations of the two bounds.
  \item In simulations, we show that convex combinations give narrower intervals when the studies' bounds are close, and CLR-based intervals are narrower than those based on sample splitting.
\end{itemize}
Our methods are not tied to a particular sensitivity model or design and require only that each study supplies asymptotically normal estimators of the ends of its band.

\section{Related Literature}

Sensitivity analysis for data fusion has recently begun to receive attention, including methods that allow different assumptions to fail in each study. \citet{lanners_data_2025} consider simultaneous violations of no unmeasured confounding and study exchangeability. They intersect bounds on conditional potential-outcome means to bound the conditional average treatment effect, then average to bound the average treatment effect (ATE). They derive doubly robust estimators for smooth outer approximations to these bounds, which support asymptotically valid inference under regularity conditions. Increasing the smoothing parameter sharpens the approximation but may induce instability in small samples. \citet{yu_using_2026} use triplet matching to align the randomized and observational samples to target the ATE in the observational treated population. They combine the sensitivity analysis $p$-values through Fisher's method, and invert the resulting tests to construct asymptotically valid confidence intervals. \citet{jiang_semiparametric_2025} study partial identification when variables observed in separate datasets have an unidentified joint distribution. They construct outer bounds from conditional first and second moments and derive semi-parametrically efficient endpoint estimators. We instead combine bounds supplied by separate studies, each analysed under its own identifying assumptions.

Our inferential framework builds directly on \citet{chernozhukov_intersection_2013} (CLR), who develop precision-corrected inference for intersection bounds along with an adaptive inequality selection step. We specialise this framework to bounding functions estimated from independent samples of different sizes and verify the conditions needed for its application. \citet{ponomarev_lower_2025} discuss how a less sharp but a more precisely estimated welfare policy can give a tighter one-sided confidence interval, and construct confidence intervals using mixtures of policies. Our use of convex combinations is the two-study analogue. We however aim to provide two-sided coverage of the intersection of bands from independent studies, including when the convex weights are estimated using a sample-splitting procedure. \citet{ji_model-agnostic_2026} show that any dual bound is conservatively biased for the sharp bound, so inference stays valid regardless of the nuisance model estimation under a sample-splitting procedure, which is of a similar flavour to our validity argument in Section~\ref{sec:convex_split}. 
\section{Methodology}
\subsection{Notation \& Setup}
\label{sec:notation}
We observe data $\mathcal{D}_1$ and $\mathcal{D}_2$ from two independent studies, indexed by $k \in \{1, 2\}$, of sizes $n_1$ and $n_2$ with $n = n_1 + n_2$, and write $P_k$ for the distribution of $\mathcal{D}_k$. We place no restriction on the design of each study or on the dependence between observations within it, beyond what is needed to estimate its band (see below). While both studies inform the same scalar causal estimand $\tau$ in a common target population, neither study point identifies $\tau$. Instead, each study is analysed under its own sensitivity model, which yields an identification set for $\tau$. We assume this set is an interval, the population band $\mathcal{B}_k = [L_k, U_k]$, whose ends are functionals of $P_k$, and that each sensitivity model is correctly specified, so that $\tau \in \mathcal{B}_k$ holds for $k = 1, 2$. For $\alpha \in (0, 1)$, let $\hat{\mathcal{C}}_k(\alpha) = [\hat L_k^-(\alpha), \hat U_k^+(\alpha)]$ denote a confidence interval for $\mathcal{B}_k$ computed from $\mathcal{D}_k$ alone. We assume that each end is asymptotically valid so that $\hat{\mathcal{C}}_k(\alpha)$ covers $\mathcal{B}_k$ with asymptotic probability at least $1 - \alpha$. We further assume that each limit is of Wald type,
\begin{equation}
  \hat L_k^-(\alpha) = \hat L_k - z_{1-\alpha/2} \hat s_{L,k}, \qquad
  \hat U_k^+(\alpha) = \hat U_k + z_{1-\alpha/2} \hat s_{U,k},
  \label{eq:wald}
\end{equation}
where $\hat s_{L,k}$ and $\hat s_{U,k}$ estimate the standard deviations of $\hat L_k$ and $\hat U_k$.

We target the intersection of the two population bands, which we call the target band,
\begin{equation}
  \mathcal{B}_0 := \mathcal{B}_1 \cap \mathcal{B}_2
  = \big[\max(L_1, L_2),\, \min(U_1, U_2)\big]
  =: [L_0, U_0].
  \label{eq:true-band}
\end{equation}
Under the assumptions above, $\tau \in \mathcal{B}_0$, and all coverage statements are made with respect to this band: a confidence interval $\hat{\mathcal{C}}$ is asymptotically valid at level $1 - \alpha$ if
\begin{equation}
  \liminf_{n \to \infty} \Pr\big(\mathcal{B}_0 \subseteq \hat{\mathcal{C}}\big) \ge 1 - \alpha.
  \label{eq:validity}
\end{equation} 
We call $|L_1 - L_2|$ and $|U_1 - U_2|$ the gaps at the lower and upper ends, and a zero gap a tie.

\subsection{Intersection Bounds}
\label{sec:CLR}

 The simplest way to combine the two studies' confidence intervals is to intersect them after correcting for multiplicity. Because the studies are independent, a \v{S}id\'ak correction \citep{sidak_rectangular_1967} at each end gives
\begin{equation}
  \hat{\mathcal{C}}_{\cap}(\alpha) = \hat{\mathcal{C}}_1(\tilde\alpha) \cap \hat{\mathcal{C}}_2(\tilde\alpha), \qquad \tilde\alpha = 2\big\{1 - (1 - \alpha/2)^{1/2}\big\},
  \label{eq:calibrated}
\end{equation}
which satisfies \eqref{eq:validity}. At the upper end, both $\hat U_1^+(\tilde\alpha) \ge U_1$ and $\hat U_2^+(\tilde\alpha) \ge U_2$ hold with asymptotic probability at least $(1 - \tilde\alpha/2)^2 = 1 - \alpha/2$, and then $\min_k \hat U_k^+(\tilde\alpha) \ge U_0$; the same holds at the lower end, and a union bound over the two ends gives coverage of $\mathcal{B}_0$ at level $1 - \alpha$. This can be shown to be a special case of the intersection-bounds method of \citet{chernozhukov_intersection_2013} (CLR), which we review next.

\subsubsection{The CLR procedure}
\label{sec:plain_clr}

\citet{chernozhukov_intersection_2013} consider a parameter bounded above by a family of bounding functions $U(v)$, $v \in V$, so that the sharp upper bound is $U_0 = \inf_{v \in V} U(v)$. The plug-in estimator $\inf_{v \in V} \hat U(v)$ is biased downwards, since the infimum favours estimates that happen to be low, and it ignores that the precision of $\hat U(v)$ may vary with $v$. They therefore propose the precision-corrected estimator
\begin{equation}
  \hat U_0(p) = \inf_{v \in V} \big\{\hat U(v) + k_{\hat V}(p)\, s(v)\big\},
  \label{eq:CLR-est}
\end{equation}
where $s(v)$ estimates the standard deviation $\sigma(v)$ of $\hat U(v)$ and $k_{\hat V}(p)$ is a critical value defined below. Setting $p = 1 - \alpha/2$ gives a one-sided upper confidence limit at level $1 - \alpha/2$.

To choose the critical value, write $Z(v) = \{U(v) - \hat U(v)\}/\sigma(v)$ for the standardised estimation error, and suppose that $s(v)$ is consistent for $\sigma(v)$, in the sense that $s(v)/\sigma(v) \to 1$ in probability uniformly in $v$. Since $U_0 \le U(v)$ for every $v$, the limit covers $U_0$ whenever $\hat U(v) + k\, s(v) \ge U(v)$ for all $v$, that is, whenever $\sup_{v \in V} Z(v) \le k$. Taking $k_V(p)$ to be the $p$-quantile of $\sup_{v \in V} Z(v)$ therefore gives coverage of at least $p$. This critical value is conservative, because only the bounding functions that attain the infimum need to be covered. CLR's adaptive inequality selection (AIS) step uses the data to drop bounding functions that are unlikely to bind, and computes the critical value over the remaining set $\hat V \subseteq V$; we refer to \citet[Section~3.2]{chernozhukov_intersection_2013} for details.

In our setting $V = \{1, 2\}$ corresponds to the two studies, with $U(1) = U_1$ and $U(2) = U_2$ so that $U_0 = \min(U_1, U_2)$. This is the saturated model of \citet[Example~1]{chernozhukov_intersection_2013}. When the study-specific upper limits are of Wald type, $\hat U_k^+(\alpha) = \hat U_k + z_{1-\alpha/2}\, s_k$, we take $s(1) = s_1$ and $s(2) = s_2$. Because the studies are independent, $Z(1)$ and $Z(2)$ are asymptotically independent standard normal variables, so without AIS, the critical value is $k_V(p) = \Phi^{-1}\big(p^{1/2}\big)$, 
the $p$-quantile of the maximum of two independent standard normals. At $p = 1 - \alpha/2$ this is the \v{S}id\'ak critical value $z_{1 - \tilde\alpha/2}$ in \eqref{eq:calibrated}, and $\hat U_0(1 - \alpha/2) = \min\{\hat U_1^+(\tilde\alpha), \hat U_2^+(\tilde\alpha)\}$ is the upper limit of the \v{S}id\'ak-corrected intersection. CLR without AIS therefore coincides with the \v{S}id\'ak-corrected intersection. 

\subsection{Convex Combinations of Bounds}

The \v{S}id\'ak-corrected intersection uses only one study’s bound at each end. We now consider convex combinations of the two studies’ bounds, which remain valid and can yield narrower intervals. For convex weights $\omega_L, \omega_U \in [0, 1]$ at the lower and upper ends respectively, define
\begin{equation}
  L(\omega_L) = \omega_L L_1 + (1 - \omega_L) L_2, \qquad
  U(\omega_U) = \omega_U U_1 + (1 - \omega_U) U_2,
  \label{eq:convex}
\end{equation}
with estimators $\hat L(\omega_L)$ and $\hat U(\omega_U)$ formed from $\hat L_k$ and $\hat U_k$ in the same way. Since $L_k \le L_0$ and $U_k \ge U_0$ for both $k$, every $L(\omega_L)$ lies at or below $L_0$ and every $U(\omega_U)$ at or above $U_0$, so $[L(\omega_L), U(\omega_U)] \supseteq \mathcal{B}_0$: each combination is a valid, though possibly conservative, band for $\tau$.

\subsubsection{Oracle convex weights}

\label{sec:oracle}

We first study the choice of convex weights, by characterising the convex weight that would give the narrowest interval if the bounds and their variances were known. We work at the upper end; the lower end is symmetric. To lighten notation, we write $s^2_k = \sigma_k^2/n_k$ for the asymptotic variance of $\hat U_k$, dropping the subscript $U$. For a convex weight $\omega_U \in [0, 1]$, the combined bound is $U(\omega_U)$ and the asymptotic variance of its estimator is
\begin{equation}
  v_U(\omega_U) = \omega_U^2 s^2_1 + (1 - \omega_U)^2 s^2_2.
  \label{eq:convex-var}
\end{equation}
The corresponding Wald upper limit at level $1 - \alpha/2$ is
\begin{equation}
    B(\omega_U) = \hat U(\omega_U) + z_{1-\alpha/2}\, \hat v_U(\omega_U)^{1/2},
\end{equation}
where $\hat v_U$ replaces $s^2_k$ by its estimate. If each $\hat{U}_k$ is asymptotically normal with variance $s^2_k$ and $\hat s^2_k/s^2_k \to 1$ in probability, $\{B(\omega_U) - Q(\omega_U)\}/v_U(\omega_U)^{1/2}$ converges in distribution to a standard normal, where
\begin{equation}
  Q(\omega_U) = U(\omega_U) + z_{1-\alpha/2}\, v_U(\omega_U)^{1/2}.
  \label{eq:oracle-obj}
\end{equation}
We denote the oracle convex weight $\omega_U^* = \arg\min_{\omega_U \in [0, 1]} Q(\omega_U)$ to be the value of $\omega_U$ that makes the interval as narrow as possible.

Writing $\Delta_U = U_1 - U_2$ for the gap between the two upper bounds, \eqref{eq:oracle-obj} becomes
\begin{equation}
  Q(\omega_U) = (U_1 - \Delta_U) + \omega_U\Delta_U + z_{1-\alpha/2}\, v_U(\omega_U)^{1/2},
  \label{eq:gap-margin}
\end{equation}
and differentiating gives
\begin{align}
  Q'(\omega_U) &= \Delta_U + z_{1-\alpha/2} \frac{\omega_U s^2_1 - (1 - \omega_U) s^2_2}{v_U(\omega_U)^{1/2}}, \\
  Q''(\omega_U) &= z_{1-\alpha/2} \frac{s^2_1 s^2_2}{v_U(\omega_U)^{3/2}} > 0,
  \label{eq:oracle-deriv}
\end{align}
so $Q$ is strictly convex and $\omega_U^*$ is unique. Evaluating $Q'$ at the endpoints gives
\begin{equation}
  \omega_U^* = 1 \iff -\Delta_U \ge z_{1-\alpha/2}\, s_1, \qquad
  \omega_U^* = 0 \iff \Delta_U \ge z_{1-\alpha/2}\, s_2,
  \label{eq:boundary}
\end{equation}
and $\omega_U^* \in (0, 1)$ otherwise. When $\Delta_U \le 0$ (the case $\Delta_U > 0$ is symmetric), $\omega_U^* = 0$ is impossible, so the oracle convex weight is interior if and only if $-\Delta_U < z_{1-\alpha/2}\, s_1$, that is, the gap is smaller than the margin of error of the tighter study. In that case, strict convexity gives $Q(\omega_U^*) < \min\{Q(0), Q(1)\}$, so the oracle limit is strictly tighter than either single-study limit. 

To be explicit, solving $Q'(\omega_U) = 0$ on the interior and combining with \eqref{eq:boundary} gives the oracle convex weight (see full derivation in Appendix~\ref{app:oracle-weight})
\begin{equation}
  \omega_U^* =
  \begin{cases}
    1, & \Delta_U \le -z_{1-\alpha/2}\, s_1, \\[1ex]
    \dfrac{1}{s^2_1 + s^2_2} \left( s^2_2 - \dfrac{\Delta_U\, s_1 s_2}{\sqrt{z_{1-\alpha/2}^2 (s^2_1 + s^2_2) - \Delta_U^2}} \right), & -z_{1-\alpha/2}\, s_1 < \Delta_U < z_{1-\alpha/2}\, s_2, \\[3ex]
    0, & \Delta_U \ge z_{1-\alpha/2}\, s_2.
  \end{cases}
  \label{eq:oracle-weight}
\end{equation}
At a tie, $\Delta_U = 0$, this is the precision weight $s^2_2/(s^2_1 + s^2_2)$, which minimises $v_U$.

\subsubsection{Estimating convex weights by sample splitting}
\label{sec:convex_split}
The oracle convex weight depends on the unknown bounds and variances, so it must be estimated. Choosing the convex weight from the same data used to form the limit makes the limit depend on that choice, and its coverage is no longer guaranteed. We therefore split each study into a training sample, used to choose the convex weight, and an evaluation sample, used to form the limit.

We write $D_{\mathrm{tr}}$ and $D_{\mathrm{eval}}$ for the training and evaluation samples of both studies, and $n_{k,\mathrm{eval}}$ for the size of study~$k$'s evaluation sample, with $n_{\mathrm{eval}} = n_{1,\mathrm{eval}} + n_{2,\mathrm{eval}}$. Estimates carry the subscript of the sample they are computed on; in particular, $\hat\sigma_{k,\mathrm{tr}}^2$ and $\hat\sigma_{k,\mathrm{eval}}^2$ both estimate $\sigma_k^2$. Since the limit is formed on the evaluation sample, both variance estimates are scaled to its size,
\[
  \hat s^2_{k,\mathrm{tr}} = \hat\sigma_{k,\mathrm{tr}}^2 / n_{k,\mathrm{eval}},
  \qquad
  \hat s^2_{k,\mathrm{eval}} = \hat\sigma_{k,\mathrm{eval}}^2 / n_{k,\mathrm{eval}},
\]
so that the training criterion targets the limit that will actually be formed. Let $\hat v_{U,\mathrm{tr}}$ and $\hat v_{U,\mathrm{eval}}$ denote $v_U$ in \eqref{eq:convex-var} with $s^2_k$ replaced by $\hat s^2_{k,\mathrm{tr}}$ and $\hat s^2_{k,\mathrm{eval}}$ respectively.  The estimated convex weight minimises the training-sample analogue of \eqref{eq:oracle-obj},
\begin{equation}
  \hat\omega_U^{\ast} := \operatorname*{arg\,min}_{\omega_U \in [0, 1]}
  \Big\{ \hat U_{\mathrm{tr}}(\omega_U) + z_{1-\alpha/2} \sqrt{\hat v_{U,\mathrm{tr}}(\omega_U)} \Big\},
  \label{eq:estimated-weight}
\end{equation}
and the upper limit is formed on the evaluation sample,
\begin{equation}
  \hat B_{\mathrm{eval}}(\omega_U) := \hat U_{\mathrm{eval}}(\omega_U) + z_{1-\alpha/2} \sqrt{\hat v_{U,\mathrm{eval}}(\omega_U)}.
  \label{eq:split-upper-limit}
\end{equation}

\begin{proposition}[Asymptotic Validity of the Upper Limit under Sample Splitting]
\label{prop:split-upper}

Let $n_{k,\mathrm{eval}} \to \infty$ for $k = 1, 2$, 
and suppose that the two studies are independent, $\sigma_1^2, \sigma_2^2 > 0$ and
\begin{enumerate}
  \item[\textup{(A1)}] the training and evaluation samples are independent, $D_{\mathrm{tr}} \perp D_{\mathrm{eval}}$;
  \item[\textup{(A2)}] $\sqrt{n_{k,\mathrm{eval}}}\,\big(\hat U_{k,\mathrm{eval}} - U_k\big) \overset{d}{\to} \mathcal{N}(0, \sigma_k^2)$ for $k = 1, 2$;
  \item[\textup{(A3)}] $\hat\sigma_{k,\mathrm{eval}}^2 \overset{p}{\to} \sigma_k^2$ for $k = 1, 2$.
\end{enumerate}
Then, 
\begin{align*}
  &\text{(i)} \ \liminf_{n_{\mathrm{eval}} \to \infty} \inf_{\omega_U \in [0, 1]} \Pr\big\{U_0 \le \hat B_{\mathrm{eval}}(\omega_U)\big\} \ge 1 - \alpha/2, \\
  &\text{(ii)} \ \liminf_{n_{\mathrm{eval}} \to \infty} \Pr\big\{U_0 \le \hat B_{\mathrm{eval}}(\hat\omega_U^*)\big\} \ge 1 - \alpha/2,
\end{align*}
where the infimum in (i) is over fixed convex weights.
\end{proposition}

\begin{proof}
    See Appendix~\ref{app:proofs}.
\end{proof}

Part (i) holds uniformly over fixed convex weights, and part (ii) follows from (i) by conditioning on the training sample: given $D_{\mathrm{tr}}$, the estimated convex weight $\hat\omega_U^*$ is fixed, and by (A1) the evaluation sample is unaffected. Conditions (A2) and (A3) hold, for example, for estimators based on Neyman-orthogonal scores. Applying Proposition~\ref{prop:split-upper} at both ends gives a valid interval for the target band. At the lower end, $\hat\omega_L^*$ maximises the training-sample analogue of
\[
  \hat A_{\mathrm{eval}}(\omega_L) := \hat L_{\mathrm{eval}}(\omega_L)
    - z_{1-\alpha/2}\sqrt{\hat v_{L,\mathrm{eval}}(\omega_L)},
\]
where $\hat v_{L,\mathrm{eval}}$ is formed from the
variance estimates of $\hat L_k$.

\begin{corollary}[Asymptotic Validity under Sample Splitting]
\label{thm:split-band-validity}

Suppose the assumptions of Proposition~\ref{prop:split-upper} hold, and that (A2) and (A3) also hold for the lower bound estimators. Then
\[
  \liminf_{n_{\mathrm{eval}} \to \infty} \Pr\!\big(\hat A_{\mathrm{eval}}(\hat\omega_L^{\ast}) \le L_{0}\ \text{and}\ U_{0} \le \hat B_{\mathrm{eval}}(\hat\omega_U^{\ast})\big)
  \ \ge\ 1-\alpha.
\]
\end{corollary}

\begin{proof}
By Proposition~\ref{prop:split-upper} and its lower-end analogue, each of the events $\{\hat A_{\mathrm{eval}}(\hat\omega_L^*) > L_0\}$ and $\{\hat B_{\mathrm{eval}}(\hat\omega_U^*) < U_0\}$ has asymptotic probability at most $\alpha/2$, and a union bound gives the result.
\end{proof}

The estimated band is also consistent for the target band: at the population level, the procedure recovers $\mathcal{B}_0$ and is not conservative. This requires only consistency of the bound estimators on both samples and vanishing training variances, which hold, for example, if (A2) and (A3) hold on both the training and evaluation samples.

\begin{proposition}[Consistency of the Estimated Band]
\label{prop:band-consistency}

Suppose that, for $k = 1, 2$, $\hat U_{k,\mathrm{tr}}$ and $\hat U_{k,\mathrm{eval}}$ converge in probability to $U_k$, and $\hat s_{k,\mathrm{tr}} \to 0$ in probability. Then $\hat U_{\mathrm{eval}}(\hat\omega_U^*) \to U_0$ in probability.
\end{proposition}

\begin{proof}
Suppose without loss of generality that $\Delta_U \le 0$, so that $U_0 = U_1$. For any convex weight, $\hat U_{\mathrm{eval}}(\omega_U) - U_0 = \omega_U(\hat U_{1,\mathrm{eval}} - U_1) + (1 - \omega_U)(\hat U_{2,\mathrm{eval}} - U_2) - (1 - \omega_U)\Delta_U$, so
\begin{equation*}
  \big|\hat U_{\mathrm{eval}}(\hat\omega_U^*) - U_0\big| \le \max_k \big|\hat U_{k,\mathrm{eval}} - U_k\big| + \lvert\Delta_U\rvert\, \mathbb{I}\{\hat\omega_U^* < 1\}.
\end{equation*}
The first term converges to zero in probability by assumption, and the second is zero when $\Delta_U = 0$. When $\Delta_U < 0$, the training-sample analogue of \eqref{eq:boundary} gives $\hat\omega_U^* = 1$ whenever $\hat U_{1,\mathrm{tr}} - \hat U_{2,\mathrm{tr}} \le -z_{1-\alpha/2}\, \hat s_{1,\mathrm{tr}}$. The left-hand side converges in probability to $\Delta_U < 0$ and the right-hand side to zero, so this event has probability tending to one.
\end{proof}

\subsubsection{CLR for Convex Combinations}
\label{sec:clr_convex}
An alternative to estimating the oracle convex weight, would be to apply the CLR procedure to all convex combinations of the two studies' bounds. We show that the resulting confidence limit is asymptotically valid whenever each study's bound estimator is asymptotically normal with a consistently estimated variance. At the upper end, take $V = [0, 1]$ and the bounding function
\begin{equation*}
  U(\omega_U, \beta) = \omega_U \beta_1 + (1 - \omega_U)\beta_2, \qquad \beta = (U_1, U_2),
\end{equation*}
so that $\inf_{\omega_U \in V} U(\omega_U, \beta) = \min(U_1, U_2) = U_0$. This is again a parametric bounding function in the sense of \citet[Section~4.1]{chernozhukov_intersection_2013}. With $n = n_1 + n_2$ and independent studies, the asymptotic covariance matrix of $\sqrt{n}(\hat\beta - \beta)$ is $\Omega = \mathrm{diag}(n\sigma_1^2/n_1,\, n\sigma_2^2/n_2)$, and the standard error of $\hat U(\omega_U) = \omega_U \hat U_1 + (1 - \omega_U)\hat U_2$ is
\begin{equation*}
  s(\omega_U) = \big\{\omega_U^2\, \hat\sigma_1^2/n_1 + (1 - \omega_U)^2\, \hat\sigma_2^2/n_2\big\}^{1/2}.
\end{equation*}
Note that restricting $V$ to be binary recovers the setting of Section~\ref{sec:plain_clr}.

\begin{proposition}[Asymptotic Validity of Convex CLR] \label{thm:clr-upper-validity}

Let the sample sizes be indexed by $n = n_1 + n_2$, with $\liminf_{n \to \infty} n_k / n > 0$ for $k = 1, 2$, and suppose that $\hat U_1$ and $\hat U_2$ are independent, $\sigma_1^2, \sigma_2^2 \in (0, \infty)$ and
\begin{enumerate}
  \item[\textup{(C1)}] $\sqrt{n_k}\,\big(\hat U_k - U_k\big) \overset{d}{\to} \mathcal{N}(0, \sigma_k^2)$ for $k = 1, 2$;
  \item[\textup{(C2)}] $\hat\sigma_k^2 - \sigma_k^2 = O_p(n^{-b})$ for some $b > 0$ and $k = 1, 2$.
\end{enumerate}
Then
\begin{equation*}
  \liminf_{n \to \infty} \Pr\big\{U_0 \le \hat U_0^{\mathrm{cvx}}\big\} \ge 1 - \alpha/2, \qquad
  \hat U_0^{\mathrm{cvx}} = \inf_{\omega_U \in [0, 1]} \big\{\hat U(\omega_U) + k_{\hat V}(1 - \alpha/2)\, s(\omega_U)\big\},
\end{equation*}
where $k_{\hat V}$ is the critical value of \citet[Definition~3]{chernozhukov_intersection_2013}.
\end{proposition}
\begin{proof}
The result follows from \citet[Theorem~4(a)(i)]{chernozhukov_intersection_2013} once their Condition~P is verified, which we do in Appendix~\ref{app:proof-clr-convex}.
\end{proof}
 
\section{Simulation Studies}
We compare procedures for constructing a confidence interval for the target band, grouped by how they obtain validity. Under sample splitting, the \emph{intersection (split)} chooses, at each end, the study whose confidence limit is tighter on the training sample and reports that study's limit from the evaluation sample, and the \emph{convex (split)} interval chooses convex weights in $[0, 1]$ by \eqref{eq:estimated-weight}. We also consider a \emph{convex (cross-fit)} interval, which estimates the convex weights for each fold on the remaining folds, so that every observation contributes to the limit; we emphasise that our theory does not cover this variant. Under CLR-based methods, we consider the \v{S}id\'ak-corrected intersection \eqref{eq:calibrated}, labelled \emph{intersection (CLR)} because it coincides with CLR without adaptive inequality selection, and its extension to convex weights, \emph{convex (CLR)} (Section~\ref{sec:clr_convex}). Finally, in Appendix~\ref{app:AIS}, we report results under the adaptive inequality selection step applied to both CLR procedures; though we find that it makes little difference in the settings we consider.

For the sample-splitting CIs, the convex weights are chosen on a training sample holding 30\% of each study and the CI is formed on the remaining 70\%, with the estimated variances scaled by $n_{\mathrm{eval}}$. Convex (cross-fit) uses 5 folds, with the variances scaled by the full sample size. Intersection (CLR) uses the \v{S}id\'{a}k critical value $\Phi^{-1}(\sqrt{1-\alpha/2})$, and convex (CLR) uses the critical value for the supremum over all convex weights (see Section~\ref{sec:clr_convex}). All convex weights, and the infimum over convex weights in convex (CLR), are computed on a grid of 1{,}001 equally spaced convex weights in $[0, 1]$. For each procedure we report the joint coverage of $\mathcal{B}_0$ in \eqref{eq:validity} at the nominal level $1 - \alpha = 0.95$, and the \textit{excess width}, the mean width of the interval minus the width of $\mathcal{B}_0$.

\subsection{Toy Simulation}
In this section we present results from a toy simulation designed to mimic a causal inference setting where we have two independent studies with separate sensitivity analyses for the same causal estimand. The target band is $\mathcal{B}_0 = [L_0, U_0] = [1, 3]$. Two independent studies, of sizes $n_1 = 2{,}000$ and $n_2 = 500$, each give a population band $[L_k, U_k]$ containing the target band: study~1's lower bound and study~2's upper bound equal those of the target band, while study~2's lower bound lies a gap $g_L \ge 0$ below it and study~1's upper bound a gap $g_U \ge 0$ above it. We write each population band as $[\mu_k - h_k, \mu_k + h_k]$ with known half-width $h_k$, generate outcomes $Y_{ki} = \mu_k + \sigma_k \varepsilon_{ki}$ with $\varepsilon_{ki} \sim \mathcal N(0, 1)$, and estimate the band by $[\hat L_k, \hat U_k] = [\bar Y_k - h_k, \bar Y_k + h_k]$. Both ends then have standard error $\mathrm{SE}_k = \sigma_k/\sqrt{n_k}$, which every CI estimates from the sample standard deviation of the outcomes it uses. We set $\mathrm{SE}_1 = 0.1$ and $\mathrm{SE}_2 = r\,\mathrm{SE}_1$, so that study~2 is noisier when $r > 1$, and vary $g_L, g_U \in \{0, 0.05, 0.1, 0.2, 0.5, 1, 2\}$ and $r \in \{1, \dots, 5\}$. Each combination $(g_L, g_U, r)$ is simulated with 5{,}000 replications.

\begin{figure}[ht]
  \centering
  \includegraphics[width=1\textwidth]{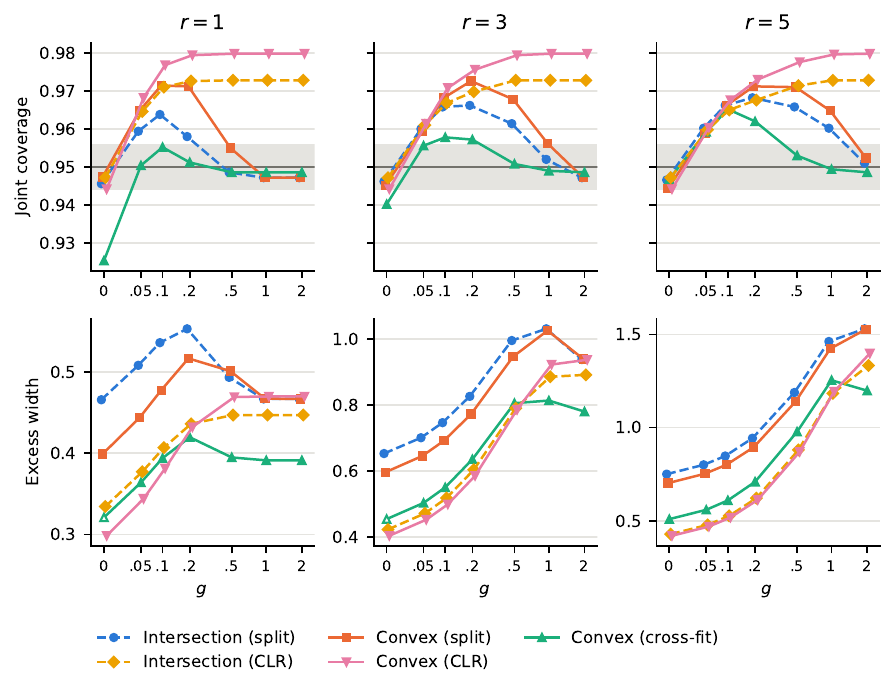}
  \caption{Toy simulation: joint coverage of $\mathcal{B}_0$ (top) and mean excess width (bottom) against the common gap $g = g_L = g_U$ (on a log scale) for $r = \mathrm{SE}_2/\mathrm{SE}_1$. Excess width is the mean interval width minus the width of $\mathcal{B}_0$. Dashed lines show intersection intervals and solid lines convex intervals; intersection (CLR) is the \v{S}id\'ak-corrected intersection~\eqref{eq:calibrated}. The grey band shows the nominal level $0.95$ within two Monte Carlo standard errors, and hollow markers show coverage more than two Monte Carlo standard errors below nominal.}
  \label{fig:toy-coverage-by-gap}
\end{figure}

Figure~\ref{fig:toy-coverage-by-gap} shows the joint coverage (top) and excess width (bottom) of the compared CIs at equal gaps $g = g_L = g_U$. All methods covered by our theory are valid up to Monte Carlo error, while convex (cross-fit) under-covers at $g = 0$ when $r$ is small. Intersection (CLR) and convex (CLR) are close to the nominal level at ties but become conservative as the gap grows. The sample-splitting CIs instead approach the nominal level at large gaps: by \eqref{eq:boundary}, the estimated convex weight then selects the tighter study, so the CI reduces to that study's one-sided limit at each end. Convex (split) is narrower than intersection (split), especially when $r$ is small, so estimating convex weights on the training sample improves on choosing a single study CI based on the same sample. Both are wider than the CLR intervals, which use all of the data to form the limit. Convex (CLR) is narrower than intersection (CLR) near ties, where pooling the two studies reduces the standard error, but slightly wider at large gaps, where the best convex weight is in $\{0,1\}$ and convex (CLR) pays a larger critical value for taking the supremum over a continuum of correlated combinations rather than two independent estimates. Convex (cross-fit) recovers much of the width lost to splitting and is narrower than intersection (CLR) when the two studies are equally precise, but it under-covers at ties.

\subsection{Causal Simulation}

We next consider two confounded observational studies, each analysed under the MSM \citet{tan_distributional_2006} with the doubly robust bound estimators of \citet{dorn_doubly-validdoubly-sharp_2025}. Both studies are drawn from one of the two data-generating processes of \citet[Section~7.1]{dorn_doubly-validdoubly-sharp_2025}, which have five uniform covariates, a logistic propensity score, and either a binary or a continuous (heteroscedastic normal) outcome (Appendix~\ref{app:dgp}). Study~1 has $n_1 = 2{,}000$ and study~2 has $n_2 = 500$ observations and each has its own sensitivity parameter, which we vary over $\Lambda_1 \in \{2, 3, 4, 5\}$ and $\Lambda_2 \in [1, 6]$ on a grid of step $0.25$. Since only the sample sizes differ, the two population bands coincide at $\Lambda_2 = \Lambda_1$. The nuisance functions are estimated by parametric models of the correct functional form, with logistic regression for the propensity score and the binary outcome and linear regression for the continuous outcome. 
We report results with 1{,}000 replications.

\providecommand{\undercov}[1]{\textbf{#1}}

\begin{figure}[htbp]
  \centering
  \includegraphics{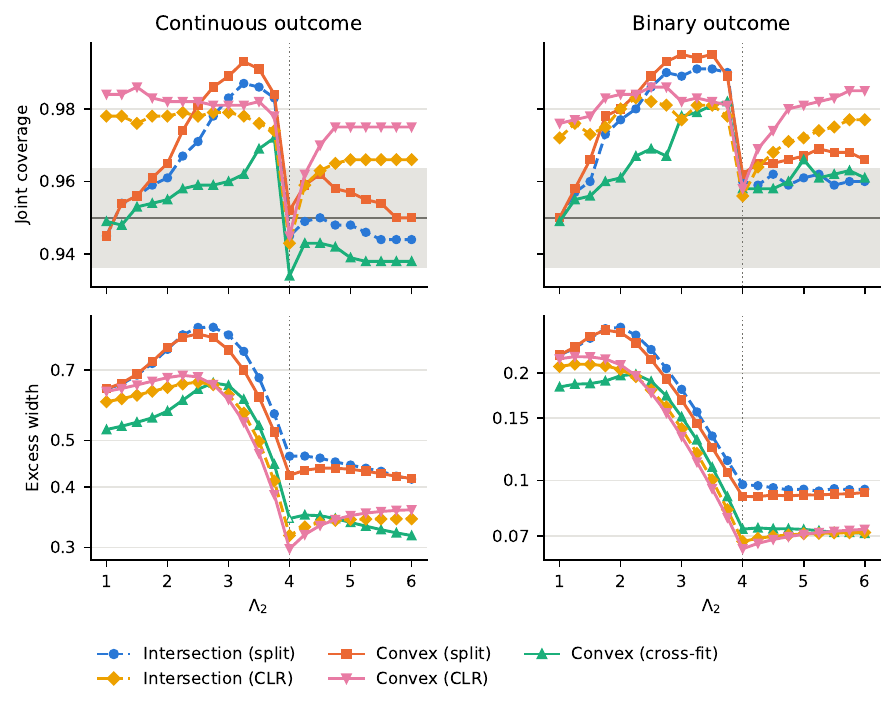}
\caption{Causal Simulation: Joint coverage (top) and mean excess width (bottom, log scale) against $\Lambda_2$ at $\Lambda_1 = 4$ with parametric nuisances, for the continuous (left) and binary (right) outcomes. Excess width is the mean interval width minus the width of $\mathcal{B}_0$. Dashed lines show intersection intervals and solid lines convex intervals; intersection (CLR) is the \v{S}id\'ak-corrected intersection~\eqref{eq:calibrated}. Hollow markers show joint coverage more than two Monte Carlo standard errors below nominal, and the dotted vertical line marks the tie, the value of $\Lambda_2$ at which the two studies' bands coincide.}
    \label{fig:causal-excess-by-lambda}
\end{figure}

Figure~\ref{fig:causal-excess-by-lambda} shows the excess width at $\Lambda_1 = 4$ as $\Lambda_2$ varies over $[1, 6]$, and the corresponding coverage. All CIs attain nominal coverage up to Monte Carlo error, except convex (cross-fit), which under-covers at the tie for the continuous outcome when $\Lambda_1 \ge 4$. Excess width is largest to the left of the tie, where study~2, the smaller study, has the narrower band and so determines $\mathcal{B}_0$. As in the toy simulation, convex (split) and convex (CLR) gain most near the tie, where pooling the two studies reduces the standard error. Far from the tie, the best convex weight is a single study, so convex (split) is about as wide as intersection (split), and convex (CLR) is slightly wider than intersection (CLR) because it pays a larger critical value for the supremum over all convex weights.

\section{Discussion}

We studied confidence intervals for the intersection of bands estimated from independent studies. Choosing convex weights on a training sample yields asymptotically valid inference by separating convex weight selection from evaluation. The convex weights trade the tightness of the combined bound against estimation uncertainty: a looser bound can yield a tighter confidence limit if it is estimated more precisely. In both simulation studies, convex combinations were most useful when the study-specific bounds were close and estimated with similar precision. Such findings are consistent with \citet{ponomarev_lower_2025}, who study how the trade-off between sharpness and precision depends on the margin condition in \citet{tsybakov_optimal_2004}, which controls the frequency of near tie events.

For substantial differences in precision the oracle convex weight lies close to the most precise estimate, and for sufficiently large gaps it selects the tighter bound. In the large gap regime, convex (CLR) can produce slightly wider intervals than intersection (CLR) because its critical value accounts for validity over all convex weights. CLR-based intervals were generally narrower than those based on sample splitting in our simulations, thus supporting CLR-based inference as a practical approach to combining study-specific bands. Cross-fitting recovered much of the precision lost to splitting and performed well at larger gaps, but under-covered near ties. Our theoretical guarantees do not cover this cross-fitted procedure, and establishing conditions for its validity remains an important direction for further work. That being said, the relative performance of sample splitting and CLR-based methods may also differ in more complex settings. Sample splitting fails to make use of all the available data and involves estimating the convex weights, whereas the larger critical value from CLR depends on the size and dependence structure of the family of bounds. Extensions to $K > 2$ studies will allow us to examine the cost of both inferential methods more broadly.

The selection of extreme bound estimates also connects this problem to the winner's curse \citep{andrews_inference_2024} and post-selection inference. See \citet{kuchibhotla_post-selection_2022} for a review, which discusses three remedies for post-selection issues and their respective advantages and disadvantages: (i) sample splitting (ii) simultaneous inference, and (iii) conditional selective inference. In this work, we consider sample splitting and a form of simultaneous inference via CLR. \citet{han_post-selection_2026} develop conditional inference for data-dependent selection rules. A natural direction for future work is therefore to extend their framework to allow for data-driven convex weights, with the aim of discussing its practical benefits compared to (i) and (ii).

\section*{Acknowledgements}
G.B. was funded by the Engineering and Physical Sciences Research Council (EPSRC) and by Novo Nordisk A/S. B.L. received funding from Novo Nordisk A/L. Novo Nordisk had no role in the conception, design, conduct, analysis, or interpretation of the work presented in this manuscript. The authors would like to thank Pawel Morzywolek, Theis Lange, Ricardo Silva, Karla Diaz-Ordaz, and the wider Joint Initiative of Causal Inference (JICI) for helpful discussions that contributed to this research. We primarily used Claude (Opus 5.5, through Claude Code), for assistance with editing the text, writing and debugging the simulation code, and for checking mathematical proofs and derivations. The authors reviewed all AI-assisted content, verified the code and theoretical results, and take full responsibility.

\newpage

\appendix

\section{Derivation of the Oracle Convex Weight}\label{app:oracle-weight}

We derive the interior case of \eqref{eq:oracle-weight}. Write $z = z_{1-\alpha/2}$ and $S = s_1^2 + s_2^2$, and let $a(\omega_U) = \omega_U s_1^2 - (1 - \omega_U) s_2^2 = S\omega_U - s_2^2$ denote the numerator in $Q'$ in \eqref{eq:oracle-deriv}. Completing the square in \eqref{eq:convex-var} gives
\[
  v_U(\omega_U) = S\omega_U^2 - 2 s_2^2\,\omega_U + s_2^2
  = S\Big(\omega_U - \frac{s_2^2}{S}\Big)^2 + \frac{s_1^2 s_2^2}{S}
  = \frac{a(\omega_U)^2 + s_1^2 s_2^2}{S}.
\]
The variance is therefore smallest at the precision weight $s_2^2/S$, where $a(\omega_U) = 0$, and $a(\omega_U)$ measures how far $\omega_U$ lies from it. The same expression gives $Q''$ in \eqref{eq:oracle-deriv}, since $S v_U(\omega_U) - a(\omega_U)^2 = s_1^2 s_2^2$.

On the range $-z s_1 < \Delta_U < z s_2$, \eqref{eq:boundary} gives $\omega_U^* \in (0, 1)$, so $Q'(\omega_U^*) = 0$, that is,
\[
  z\, a(\omega_U^*) = -\Delta_U\, v_U(\omega_U^*)^{1/2}.
\]
Since $z$ and $v_U^{1/2}$ are positive, $a(\omega_U^*)$ has the opposite sign to $\Delta_U$. Squaring both sides and substituting the expression for $v_U$ above gives $S z^2 a(\omega_U^*)^2 = \Delta_U^2\{a(\omega_U^*)^2 + s_1^2 s_2^2\}$, or
\[
  a(\omega_U^*)^2\,\big(z^2 S - \Delta_U^2\big) = \Delta_U^2\, s_1^2 s_2^2 .
\]
On this range $\Delta_U^2 < z^2 \max(s_1^2, s_2^2) < z^2 S$, so the factor $z^2 S - \Delta_U^2$ is positive, and taking the root with the sign opposite to that of $\Delta_U$ gives
\[
  a(\omega_U^*) = -\frac{\Delta_U\, s_1 s_2}{\sqrt{z^2 S - \Delta_U^2}} .
\]
Solving $S\omega_U^* - s_2^2 = a(\omega_U^*)$ for $\omega_U^*$ gives the middle case of \eqref{eq:oracle-weight}.

\section{Proof of Proposition~\ref{prop:split-upper}}\label{app:proofs}

\subsection{Asymptotic Validity under Sample Splitting}

Validity does not require the estimated convex weight to be consistent. Every convex weight gives an outer bound, $U(\omega) \ge U_{0}$, so, conditional on the training sample, it suffices that the evaluation-sample limit is valid uniformly over convex weights. This reduction is the argument of \citet[Theorem~3.1]{ji_model-agnostic_2026}, with the outer-bound property in place of weak duality. We state some important lemmas for the proof of Proposition~\ref{prop:split-upper}.

\begin{lemma}[Monotone Expectation]
\label{lem:monotone-expectation}
Let $(A_n)_{n\ge1}$ and $B$ be random variables with distribution functions $F_{A_n}$ and $F_B$, and let $g:\mathbb{R}\to[0,1]$ be monotone. If $F_{A_n} \to F_B$ uniformly, i.e.\ for all $\varepsilon > 0$ there exists $N$ such that $\sup_{x\in\mathbb{R}} \lvert F_{A_n}(x) - F_B(x) \rvert \le \varepsilon$ for all $n \ge N$, then, for the same $\varepsilon$ and $N$, $\lvert \mathbb{E}\{g(A_n)\} - \mathbb{E}\{g(B)\} \rvert \le \varepsilon$ for all $n \ge N$. More precisely, $\lvert \mathbb{E}\{g(A_n)\} - \mathbb{E}\{g(B)\} \rvert \le \sup_{x\in\mathbb{R}} \lvert F_{A_n}(x) - F_B(x) \rvert$ for every $n$.
\end{lemma}

\begin{proof}
For a random variable $V$ with values in $[0,1]$, $\mathbb{E}\{V\} = \int_0^1 \Pr(V > t)\,dt$. Applying this to $g(A_n)$ and $g(B)$ (LOTUS) and using linearity of expectation gives
\[
  \big\lvert \mathbb{E}\{g(A_n)\} - \mathbb{E}\{g(B)\} \big\rvert
  \le \int_0^1 \big\lvert \Pr\big(g(A_n) > t\big) - \Pr\big(g(B) > t\big) \big\rvert\,dt .
\]
By monotonicity the integrand is easy to quantify. Fix $t \in [0,1]$ and, without loss of generality, let $g$ be non-increasing (the non-decreasing case is the same, with half-lines to the right). Let $H_t = \{y : g(y) > t\}$. If $y \in H_t$ and $y' \le y$, then $g(y') \ge g(y) > t$, so $y' \in H_t$. Hence $H_t$ is $\emptyset$, $\mathbb{R}$, $(-\infty, c_t]$ or $(-\infty, c_t)$ for some $c_t \in \mathbb{R}$, and $\Pr(g(A_n) > t) = \Pr(A_n \in H_t)$, likewise for $B$. The assumption is
\[
  \sup_{c_t \in \mathbb{R}} \big\lvert \Pr(A_n \le c_t) - \Pr(B \le c_t) \big\rvert \le \varepsilon \qquad (n \ge N),
\]
which covers $\emptyset$, $\mathbb{R}$ and $(-\infty, c_t]$ directly. For $(-\infty, c_t) = \bigcup_{m\ge1} (-\infty, c_t - 1/m]$, continuity of probability gives $\Pr(A_n < c_t) = \lim_{m\to\infty} \Pr(A_n \le c_t - 1/m)$, and likewise for $B$, so the bound passes to the limit. The integrand is therefore at most $\varepsilon$ for every $t$, and $\lvert \mathbb{E}\{g(A_n)\} - \mathbb{E}\{g(B)\} \rvert \le \int_0^1 \varepsilon\,dt = \varepsilon$. The same argument with $\varepsilon$ replaced by $\sup_{x\in\mathbb{R}} \lvert F_{A_n}(x) - F_B(x) \rvert$ gives the bound for every $n$.
\end{proof}

\begin{lemma}[Consistency of Variance over Convex Weights]
\label{lem:variance-ratio}
Let $\hat\sigma_k^2 \overset{p}{\to} \sigma_k^2 > 0$ as $n \to \infty$ for $k = 1, 2$, as in (A3) of Proposition~\ref{prop:split-upper}, and let $(\omega_n)_{n\ge1} \subset [0,1]$ be any deterministic sequence (the convex weights in Proposition~\ref{prop:split-upper} are all $\sigma(D_{\mathrm{tr}})$-measurable). With
\[
  \hat v_n(\omega_n) = \omega_n^2\,\frac{\hat\sigma_1^2}{n_1} + (1-\omega_n)^2\,\frac{\hat\sigma_2^2}{n_2},
  \qquad
  v_n(\omega_n) = \omega_n^2\,\frac{\sigma_1^2}{n_1} + (1-\omega_n)^2\,\frac{\sigma_2^2}{n_2},
\]
we have $\hat v_n(\omega_n)/v_n(\omega_n) \overset{p}{\to} 1$, i.e.\ $\lim_{n\to\infty} \Pr\big( \lvert \hat v_n(\omega_n)/v_n(\omega_n) - 1 \rvert < \varepsilon \big) = 1$ for every $\varepsilon > 0$.
\end{lemma}

\begin{proof}
Let
\[
  a_n^2 = \frac{\omega_n^2\,\sigma_1^2/n_1}{v_n(\omega_n)},
  \qquad
  b_n^2 = \frac{(1-\omega_n)^2\,\sigma_2^2/n_2}{v_n(\omega_n)},
\]
so $a_n^2, b_n^2 \ge 0$ and $a_n^2 + b_n^2 = 1$, i.e.\ $(a_n, b_n)$ lies on the unit circle. With $X_n = \hat\sigma_1^2/\sigma_1^2 - 1$ and $Y_n = \hat\sigma_2^2/\sigma_2^2 - 1$,
\[
  \frac{\hat v_n(\omega_n)}{v_n(\omega_n)} - 1
  = a_n^2\,\frac{\hat\sigma_1^2}{\sigma_1^2} + b_n^2\,\frac{\hat\sigma_2^2}{\sigma_2^2} - 1
  = a_n^2 X_n + b_n^2 Y_n .
\]
Define the events $\mathcal{T}_n = \{\lvert a_n^2 X_n + b_n^2 Y_n \rvert < \varepsilon\}$, $\mathcal{Z}_n = \{a_n^2 \lvert X_n \rvert + b_n^2 \lvert Y_n \rvert < \varepsilon\}$ and $\mathcal{A}_n = \{\lvert X_n \rvert < \varepsilon\} \cap \{\lvert Y_n \rvert < \varepsilon\}$. By the triangle inequality $\mathcal{Z}_n \subseteq \mathcal{T}_n$, and on $\mathcal{A}_n$ we have $a_n^2 \lvert X_n \rvert + b_n^2 \lvert Y_n \rvert < (a_n^2 + b_n^2)\varepsilon = \varepsilon$, so $\mathcal{A}_n \subseteq \mathcal{Z}_n \subseteq \mathcal{T}_n$. By the union bound and (A3),
\[
  \Pr(\mathcal{A}_n) \ge 1 - \Pr(\lvert X_n \rvert \ge \varepsilon) - \Pr(\lvert Y_n \rvert \ge \varepsilon) \to 1,
\]
and $\mathcal{A}_n$ does not depend on $(\omega_n)_{n\ge1}$. Hence $\Pr(\mathcal{T}_n) \to 1$ for every sequence $(\omega_n)_{n\ge1}$, that is, $\hat v_n(\omega_n)/v_n(\omega_n) \overset{p}{\to} 1$.
\end{proof}

\begin{proof}[Proof of Proposition~\ref{prop:split-upper}]
  Throughout this proof we remove the subscript on $\omega_U$ and write $\omega$ or $\omega_n$ instead, for reasons that will become obvious during the proof. We also remove the subscript on $v_U$ as this proof only considers the upper bound. Further notation includes: $s^2_{k, n} = \frac{\sigma_k^2}{n_{k, \mathrm{eval}}}$, $v_n(\omega) = \omega^2 s^2_{1, n} + (1-\omega)^2 s^2_{2, n}$, and $\hat v_n(\omega) = \omega^2 \frac{\hat\sigma_{1,\mathrm{eval}}^{2}}{n_{1,\mathrm{eval}}} + (1-\omega)^2 \frac{\hat\sigma_{2,\mathrm{eval}}^{2}}{n_{2,\mathrm{eval}}}$. Since, we only consider the evaluation split in the following proof we drop the $\mathrm{eval}$ subscript.

  Write $T_n(\omega_n) = \frac{U(\omega_n) - \hat U(\omega_n)}{\sqrt{v_n(\omega_n)}}$, and $\hat T_n(\omega_n)$ for the same ratio with $\hat v_n(\omega_n)$ in place of $v_n(\omega_n)$. Let $Z_k = \sqrt{n_k}\,(U_k - \hat U_k)/\sigma_k$, with distribution function $F_k$; both depend on $n$. By (A2), the symmetry of the normal distribution and P\'olya's theorem (convergence in distribution to a continuous limit is uniform),
  \begin{equation}
    \lvert F_k(x) - \Phi(x) \rvert \le \varepsilon_k := \sup_{y\in\mathbb{R}} \lvert F_k(y) - \Phi(y) \rvert \to 0 \qquad \text{for all } x \in \mathbb{R},\ k = 1, 2.
    \label{eq:polya}
    \tag{$\ast$}
  \end{equation}

  We first reduce the problem to deterministic convex weights; here $\omega_n$ is the convex weight used at sample size $n$, and $\omega$ only the variable of an infimum over $[0,1]$. By \eqref{eq:true-band}, $U_{0} = \min(U_1, U_2)$, and $U(\omega_n)$ is a convex combination of $U_1$ and $U_2$, so $U(\omega_n) \ge U_{0}$. Since the event $\hat T_n(\omega_n) \le z_{1-\alpha/2}$ implies $U(\omega_n) \le \hat B(\omega_n)$,
  \[
    \Pr\!\big(U_{0} \le \hat B(\omega_n)\big) \;\ge\; \Pr\!\big(\hat T_n(\omega_n) \le z_{1-\alpha/2}\big)
    \qquad \text{for every deterministic } \omega_n \in [0,1].
  \]
  By (A1), the estimated oracle convex weight, written $\hat\omega_n^{\ast}$ here, or any other $\sigma(D_{\mathrm{tr}})$-measurable convex weight, is independent of the evaluation sample and so fixed given $D_{\mathrm{tr}}$. Hence,
  \[
    \Pr\!\big(U_{0} \le \hat B(\hat\omega_n^{\ast})\big)
    = \mathbb{E}_{D_{\mathrm{tr}}}\!\Big[\Pr\!\big(U_{0} \le \hat B(\hat\omega_n^{\ast}) \,\big|\, D_{\mathrm{tr}}\big)\Big]
    \ge \inf_{\omega\in[0,1]} \Pr\!\big(\hat T_n(\omega) \le z_{1-\alpha/2}\big).
  \]
  It is therefore enough to show that $\liminf_{n\to\infty} \inf_{\omega\in[0,1]} \Pr(\hat T_n(\omega) \le z_{1-\alpha/2}) \ge 1-\alpha/2$.

  We now show that $T_n(\omega_n)$ is asymptotically standard normal, irrespective of the convex weight. Since $U(\omega_n) - \hat U(\omega_n) = \omega_n(U_1 - \hat U_1) + (1-\omega_n)(U_2 - \hat U_2)$, we can write $T_n(\omega_n) = aZ_1 + bZ_2$ and, adding and subtracting $Q(x)$ and $R(x)$, rewrite
  \begin{align*}
    &\sup_{x\in\mathbb{R}} \big\lvert \Pr\!\big(T_n(\omega_n) \le x\big) - \Phi(x) \big\rvert \\
    &\quad\le \underbrace{\sup_{x\in\mathbb{R}} \big\lvert \Pr(aZ_1 + bZ_2 \le x) - Q(x) \big\rvert}_{\text{(i)}}
      + \underbrace{\sup_{x\in\mathbb{R}} \big\lvert Q(x) - R(x) \big\rvert}_{\text{(ii)}}
      + \underbrace{\sup_{x\in\mathbb{R}} \big\lvert R(x) - \Phi(x) \big\rvert}_{\text{(iii)}},
  \end{align*}
  where, for fixed $x \in \mathbb{R}$ and $a > 0$, $u(y) = (x - by)/a$, $Q(x) = \mathbb{E}\{\Phi(u(Z_2))\}$ and $R(x) = \mathbb{E}\{\Phi(u(W_2))\}$, with $W_2 \sim \mathcal{N}(0,1)$ and $Z_2 \sim F_2$, and
  \[
    a = \omega_n \frac{s_{1,n}}{\sqrt{v_n(\omega_n)}},
    \qquad
    b = (1-\omega_n) \frac{s_{2,n}}{\sqrt{v_n(\omega_n)}}.
  \]
  So $a, b \ge 0$, $a^2 + b^2 = 1$, and the convex weight enters only through $a$ and $b$, not through $Z_1$ and $Z_2$.

  The edge case $a = 0$ is not a problem: it implies $\omega_n = 0$, so $T_n(\omega_n) = Z_2$ and, by \eqref{eq:polya}, the supremum equals $\varepsilon_2$.

  For $a > 0$ we begin with (i). Since $aZ_1 + bZ_2 \le x \iff Z_1 \le u(Z_2)$ and $Z_1 \perp Z_2$, conditioning on $Z_2$ gives $\Pr(aZ_1 + bZ_2 \le x) = \mathbb{E}\{F_1(u(Z_2))\}$. By linearity of expectation and \eqref{eq:polya}, which holds at every point,
  \[
    \text{(i)} = \sup_{x\in\mathbb{R}} \big\lvert \mathbb{E}\{F_1(u(Z_2)) - \Phi(u(Z_2))\} \big\rvert
    \le \sup_{x\in\mathbb{R}} \mathbb{E}\big\{\lvert F_1(u(Z_2)) - \Phi(u(Z_2)) \rvert\big\}
    \le \varepsilon_1 \to 0 .
  \]

  For (ii), fix $x$ and let $g(y) = \Phi(u(y))$, which takes values in $[0,1]$ and is non-increasing in $y$, since $\Phi$ is non-decreasing, $a > 0$ and $b \ge 0$. Lemma~\ref{lem:monotone-expectation} with $A_n = Z_2$ and $B = W_2$ gives $\lvert Q(x) - R(x) \rvert \le \varepsilon_2$ for every $x$, so (ii) is at most $\varepsilon_2 \to 0$.

  (iii) is $0$, because we have two normal CDFs: with $W_1 \sim \mathcal{N}(0,1)$ independent of $W_2$, $R(x) = \Pr(aW_1 + bW_2 \le x) = \Phi(x)$ for every $x$, as $aW_1 + bW_2 \sim \mathcal{N}(0, a^2 + b^2) = \mathcal{N}(0,1)$. Thus, without specifying $\omega_n$,
  \[
    \sup_{\omega\in[0,1]} \sup_{x\in\mathbb{R}} \big\lvert \Pr\!\big(T_n(\omega) \le x\big) - \Phi(x) \big\rvert \le \varepsilon_1 + \varepsilon_2 \to 0,
  \]
  and in particular $T_n(\omega_n) \overset{d}{\to} \mathcal{N}(0,1)$ for every sequence $(\omega_n)_{n\ge1} \subset [0,1]$.

  Here we move from known to estimated variances. Applying Slutsky's lemma for every fixed $\omega$ is not enough, as it only provides pointwise convergence in $\omega$. Instead we apply Lemma~\ref{lem:variance-ratio}, then Slutsky's lemma along an arbitrary sequence: for any $(\omega_n)_{n\ge1}$ we have $T_n(\omega_n) \overset{d}{\to} \mathcal{N}(0,1)$ and $\hat v_n(\omega_n)/v_n(\omega_n) \overset{p}{\to} 1$. On $\{\hat v_n(\omega_n) > 0\}$, whose probability tends to one by Lemma~\ref{lem:variance-ratio}, $\hat T_n(\omega_n) = T_n(\omega_n) \sqrt{v_n(\omega_n)/\hat v_n(\omega_n)}$, and $y \mapsto 1/\sqrt{y}$ is continuous at $1$, so Slutsky's lemma gives $\hat T_n(\omega_n) \overset{d}{\to} \mathcal{N}(0,1)$ for any sequence.

  A convex weight attaining the infimum may change with $n$, which is why we work with sequences rather than a single fixed $\omega$. For each $n$, choose $\omega_n \in [0,1]$ with
  \[
    \Pr\!\big(\hat T_n(\omega_n) \le z_{1-\alpha/2}\big) \;\le\; \inf_{\omega\in[0,1]} \Pr\!\big(\hat T_n(\omega) \le z_{1-\alpha/2}\big) + \frac{1}{n}.
  \]
  Along this sequence $\Pr(\hat T_n(\omega_n) \le z_{1-\alpha/2}) \to \Phi(z_{1-\alpha/2}) = 1-\alpha/2$, as $\Phi$ is continuous, so
  \[
    \liminf_{n\to\infty}\, \inf_{\omega\in[0,1]} \Pr\!\big(\hat T_n(\omega) \le z_{1-\alpha/2}\big) \;\ge\; 1-\alpha/2,
  \]
  which by the reduction above proves both claims.
\end{proof}

\section{Proof of Proposition~\ref{thm:clr-upper-validity}}
\label{app:proof-clr-convex}
We verify Condition~P of \citet[Section~4.1]{chernozhukov_intersection_2013}, after which their Theorem~4(a)(i) gives the result. In their notation, $v = \omega_U$, $V = [0, 1]$, the bounding function is $\theta_n(v, \beta) = U(\omega_U, \beta)$ with $\beta = (U_1, U_2)' \in B = \mathbb{R}^2$, and $\hat\beta = (\hat U_1, \hat U_2)'$. Take
\begin{equation*}
  \Omega_n = \mathrm{diag}\big(n\sigma_1^2/n_1,\, n\sigma_2^2/n_2\big), \qquad \hat\Omega_n = \mathrm{diag}\big(n\hat\sigma_1^2/n_1,\, n\hat\sigma_2^2/n_2\big).
\end{equation*}
The gradient of the bounding function is $p(\omega_U) = \partial U(\omega_U, \beta)/\partial\beta = (\omega_U, 1 - \omega_U)'$, so the standard error $n^{-1/2}\lVert p(\omega_U)'\hat\Omega_n^{1/2}\rVert$ used by \citet{chernozhukov_intersection_2013} equals $s(\omega_U)$, and $\hat U_0^{\mathrm{cvx}}$ is their estimator $\hat\theta_{n0}(p)$ with $p = 1 - \alpha/2$. Each part of Condition~P is stated in italics below, followed by its verification.
\begin{enumerate}
  \item[\textup{P(i)}] \emph{The bounding function is a known function $\theta_n(v, \beta)$ of a finite-dimensional parameter $\beta \in B$, where $V$ is compact and neither $V$ nor $B$ depends on $n$.} Here $U(\omega_U, \beta) = \omega_U\beta_1 + (1 - \omega_U)\beta_2$ is known, and $V = [0, 1]$ and $B = \mathbb{R}^2$ are fixed.
  \item[\textup{P(ii)}] \emph{The map $(v, \beta) \mapsto \partial\theta_n(v, \beta)/\partial\beta$ is uniformly Lipschitz, with a Lipschitz constant that does not depend on $n$.} Here the gradient $p(\omega_U)$ depends on neither $\beta$ nor $n$, and $\lVert p(\omega) - p(\omega') \rVert = 2^{1/2}\lvert \omega - \omega' \rvert$, so the Lipschitz constant is $2^{1/2}$.
  \item[\textup{P(iii)}] \emph{$\Omega_n^{-1/2}\sqrt{n}(\hat\beta - \beta) = N_2 + o_p(1)$, where $N_2 \sim N(0, I_2)$.} The components of $\Omega_n^{-1/2}\sqrt{n}(\hat\beta - \beta)$ are $\sqrt{n_k}(\hat U_k - U_k)/\sigma_k$ for $k = 1, 2$. They are independent because the two studies are, and each converges in distribution to $N(0, 1)$ by (C1), so the vector converges in distribution to $N(0, I_2)$. By Skorohod's representation theorem, it can then be constructed on a common probability space with $N_2$ so that the difference is $o_p(1)$, as in \citet[Example~1]{chernozhukov_intersection_2013}.
  \item[\textup{P(iv)}] \emph{$\lVert \partial\theta_n(v, \beta)/\partial\beta \rVert$ is bounded away from zero uniformly in $v$ and $n$, and the eigenvalues of $\Omega_n$ are bounded above and away from zero uniformly in $n$.} We have $\lVert p(\omega_U) \rVert^2 = \omega_U^2 + (1 - \omega_U)^2 \ge 1/2$, with equality at $\omega_U = 1/2$. The eigenvalues of $\Omega_n$ are $n\sigma_k^2/n_k$. They are at least $\sigma_k^2 > 0$ because $n_k \le n$, and they are bounded above for all sufficiently large $n$ because $\sigma_k^2 < \infty$ and $\liminf_{n \to \infty} n_k/n > 0$.
  \item[\textup{P(v)}] \emph{There is an estimator $\hat\Omega_n$ with $\hat\Omega_n - \Omega_n = O_p(n^{-b})$ for some $b > 0$.} Since $\hat\Omega_n - \Omega_n$ is diagonal, $\lVert \hat\Omega_n - \Omega_n \rVert = \max_k (n/n_k)\lvert \hat\sigma_k^2 - \sigma_k^2 \rvert$, which is $O_p(n^{-b})$ by (C2) because $n/n_k$ is bounded. \qed
\end{enumerate} %
\section{Data-Generating Processes for the Causal Simulation}
\label{app:dgp}
Following \citet[Section~7.1]{dorn_doubly-validdoubly-sharp_2025}, both studies are drawn from one of the two data-generating processes below. In both, the covariates and treatment are generated as
\begin{align*}
    X &\sim \mathrm{Uniform}\big([-1,1]^5\big), \\
    Z \mid X &\sim \mathrm{Bernoulli}\left(\frac{1}{1 + \exp\big(X_1 + 0.5\,\mathbb{I}\{X_2 > 0\} + 0.5\,X_2 X_3\big)}\right).
\end{align*}
\paragraph{Binary outcome.}
\begin{align*}
    Y \mid X, Z &\sim \mathrm{Bernoulli}\left(\frac{1}{1 + \exp\big(0.5\,X_1 + X_2 + 0.25\,X_2 X_3\big)}\right).
\end{align*}
\paragraph{Continuous outcome.} The outcome follows a heteroscedastic normal distribution,
\begin{align*}
    Y \mid X, Z &\sim N\Big(2\,\mathrm{sign}(X_1) + X_2 + X_2 X_3,\ \big(1 + X_4^2\big)^2\Big).
\end{align*}
In both cases, $Y$ does not depend on $Z$, so the ATE is $0$.

Each population band is given by the sharp bounds of \citet{dorn_doubly-validdoubly-sharp_2025}: for the continuous outcome these have the closed form $[-\tfrac{4}{3}K_\Lambda, \tfrac{4}{3}K_\Lambda]$ with $K_\Lambda = \{(\Lambda^2 - 1)/\Lambda\}\,\phi\{\Phi^{-1}(\Lambda/(\Lambda + 1))\}$, while for the binary outcome we approximate them by Monte Carlo (Appendix~\ref{app:population-band}).

\subsection{Population Bands}\label{app:population-band}
\citet{dorn_sharp_2023-1} provide coverage statements with respect to each study's population band, which they call the sharp bounds. In the binary case, the population band does not admit a closed form and is instead approximated by Monte Carlo over a large sample of covariates. The reason is that the conditional value at risk of a Bernoulli outcome depends on a minimum, $\mathrm{CVaR}_\eta = \min\{1, \mu/(1-\eta)\}$, so the sharp bounds are expectations over $X$ of minima and maxima of the logistic functions $e(X)$ and $\mu(X)$, which cannot be evaluated analytically. The continuous case, however, does admit a closed form.

\paragraph{Continuous outcomes.} The derivation relies on the conditional value at risk, the average of the quantiles of $Y$ above level $\eta$,
\begin{equation*}
    \mathrm{CVaR}_\eta(Y) = \frac{1}{1-\eta}\int_\eta^1 Q_u\,du,
\end{equation*}
where $Q_u$ is the $u$-quantile of $Y$.\footnote{When $Y$ is continuous, $\mathrm{CVaR}_\eta(Y) = \mathbb{E}[Y \mid Y \geq Q_\eta]$, the mean of the largest $100(1-\eta)\%$ of outcomes.} For a normal distribution,
\begin{equation*}
    Y \sim N(m, \sigma^2) \quad \Longrightarrow \quad \mathrm{CVaR}_\eta(Y) = m + \sigma\,\frac{\phi\big(\Phi^{-1}(\eta)\big)}{1 - \eta},
\end{equation*}
where $\phi$ and $\Phi$ are the standard normal density and distribution function, and $\eta = \Lambda/(1+\Lambda)$ \citep{dorn_doubly-validdoubly-sharp_2025}. In the DGP above, $m = \mu(x,z) = 2\,\mathrm{sign}(x_1) + x_2 + x_2 x_3$ and $\sigma = 1 + x_4^2$, so
\begin{equation*}
    \mathrm{CVaR}_\eta(x,z) = 2\,\mathrm{sign}(x_1) + x_2 + x_2 x_3 + \big(1 + x_4^2\big)\frac{\phi\big(\Phi^{-1}(\eta)\big)}{1 - \eta}.
\end{equation*}

From Proposition~3 of \citet{dorn_doubly-validdoubly-sharp_2025} we have
\begin{align*}
    \psi_1^{+} &= \mathbb{E}\{ ZY + (1-Z) \rho^+ (X,1)\}\\
    \rho^+(x,z) &=\Lambda^{-1}\mu(x,z) + (1-\Lambda^{-1})\mathrm{CVaR}_\eta(x,z)\\
    \eta &= \frac{\Lambda}{\Lambda + 1}
\end{align*}
The bounds $\psi_1^-$, $\psi_0^+$ and $\psi_0^-$ follow by exchanging $Y$ with $-Y$ and/or $Z$ with $1-Z$, and the sharp bounds on the ATE are differences of the sharp bounds on the counterfactual means \citep[Section~3]{dorn_doubly-validdoubly-sharp_2025}. Write $m(x) := 2\,\mathrm{sign}(x_1) + x_2 + x_2 x_3$ and $\sigma(x) := 1 + x_4^2$ for the conditional mean and standard deviation of $Y$, and $z_\eta := \Phi^{-1}(\eta)$. Neither $m$ nor $\sigma$ depends on $z$, since $Y$ does not depend on $Z$.

Plugging the normal CVaR into $\rho^+$ and using $1 - \eta = 1/(\Lambda+1)$ gives
\begin{equation*}
    \rho^+(x,1) = m(x) + \big(1 - \Lambda^{-1}\big)(\Lambda + 1)\,\sigma(x)\,\phi(z_\eta) = m(x) + \sigma(x)\,\frac{(\Lambda - 1)(\Lambda + 1)}{\Lambda}\,\phi(z_\eta).
\end{equation*}
Defining
\begin{equation*}
    K_\Lambda := \frac{\Lambda^2 - 1}{\Lambda}\,\phi\left(\Phi^{-1}\left(\frac{\Lambda}{\Lambda + 1}\right)\right),
\end{equation*}
we have $\rho^+(x,1) = m(x) + \sigma(x) K_\Lambda$ and, by the symmetry of the normal distribution, $\rho^-(x,0) = m(x) - \sigma(x) K_\Lambda$.

Since $\mathbb{E}\{Y \mid X, Z\} = m(X)$, the tower property gives $\mathbb{E}\{ZY\} = \mathbb{E}\{Z\,m(X)\}$, and hence
\begin{align*}
    \psi_1^+ &= \mathbb{E}\{Z\,m(X)\} + \mathbb{E}\{(1-Z)\big(m(X) + \sigma(X) K_\Lambda\big)\} \\
    &= \mathbb{E}\{m(X)\} + K_\Lambda\, \mathbb{E}\{(1-Z)\,\sigma(X)\} \\
    &= \mathbb{E}\{m(X)\} + K_\Lambda\, \mathbb{E}\{(1-e(X))\,\sigma(X)\},
\end{align*}
where the last line uses the tower property again, now conditioning on $X$ alone: for any function $h$,
\begin{equation*}
    \mathbb{E}\{Z\,h(X)\} = \mathbb{E}\big\{\mathbb{E}\{Z \mid X\}\,h(X)\big\} = \mathbb{E}\{e(X)\,h(X)\},
\end{equation*}
here applied with $h = \sigma$.

The same argument with the two arms exchanged gives
\begin{equation*}
    \psi_0^- = \mathbb{E}\{(1-Z)\,m(X)\} + \mathbb{E}\{Z\big(m(X) - \sigma(X) K_\Lambda\big)\} = \mathbb{E}\{m(X)\} - K_\Lambda\, \mathbb{E}\{e(X)\,\sigma(X)\}.
\end{equation*}

On subtracting, the propensity score $e(X)$ drops out because $\sigma$ is the same in both arms, leaving
\begin{equation*}
    \psi_{\mathrm{ATE}}^+ = \psi_1^+ - \psi_0^- = K_\Lambda\, \mathbb{E}\{(1-e(X))\,\sigma(X) + e(X)\,\sigma(X)\} = K_\Lambda\, \mathbb{E}\{\sigma(X)\}.
\end{equation*}

Finally, since $X_4 \sim \mathrm{Uniform}[-1,1]$,
\begin{equation*}
    \mathbb{E}\{\sigma(X)\} = 1 + \mathbb{E}\{X_4^2\} = 1 + \int_{-1}^{1} \frac{x^2}{2}\,dx = 1 + \frac{1}{3} = \frac{4}{3},
\end{equation*}

so the sharp upper bound on the ATE is
\begin{equation*}
    \psi_{\mathrm{ATE}}^+ = \frac{4}{3}\cdot\frac{\Lambda^2 - 1}{\Lambda}\,\phi\left(\Phi^{-1}\left(\frac{\Lambda}{\Lambda + 1}\right)\right).
\end{equation*}
The lower bound follows in the same way with the signs flipped,
\begin{align*}
    \psi_{\mathrm{ATE}}^- &= \psi_1^- - \psi_0^+ \\
    &= \big(\mathbb{E}\{m(X)\} - K_\Lambda \mathbb{E}\{(1-e(X))\,\sigma(X)\}\big) - \big(\mathbb{E}\{m(X)\} + K_\Lambda \mathbb{E}\{e(X)\,\sigma(X)\}\big) \\
    &= -K_\Lambda\, \mathbb{E}\{\sigma(X)\} = -\psi_{\mathrm{ATE}}^+,
\end{align*}
so the population band is symmetric about the true ATE of $0$, and collapses to it at $\Lambda = 1$, where $K_1 = 0$.

\paragraph{Binary outcomes.} We follow the same structure as above, and rely once again on Proposition~3. The difference is that the outcome distribution is a Bernoulli and so relies on Bernoulli quantiles.
\begin{equation*}
    Q_\eta(x) = \inf\{y : \mathbb{P}(Y \leq y \mid X = x) \geq \eta\} =
    \begin{cases}
        0, & \eta \leq 1 - \mu(x), \\
        1, & \eta > 1 - \mu(x),
    \end{cases}
    \qquad \eta \in (0, 1),
\end{equation*}
where $\mu(x) = \mathbb{P}(Y = 1 \mid X = x)$. Using the above, we can derive the CVaR and thus $\rho$.

Since $Q_u(x) = \mathbb{I}\{u > 1 - \mu(x)\}$, the integrand in the CVaR equals one for $u > 1-\mu(x)$ and zero otherwise, so the integral over the half-open interval $(\eta, 1]$ is the length of the half-open interval $(\max\{\eta, 1-\mu(x)\}, 1]$,
\begin{equation*}
    \int_\eta^1 Q_u(x)\,du = 1 - \max\{\eta, 1-\mu(x)\} = \min\{1-\eta, \mu(x)\},
\end{equation*}
where the second equality uses $1 - \max\{a, b\} = \min\{1-a, 1-b\}$. Dividing by $1 - \eta = 1/(\Lambda+1)$ gives
\begin{equation*}
    \mathrm{CVaR}_\eta(x) = \min\left\{1, \frac{\mu(x)}{1-\eta}\right\} = \min\big\{1, (\Lambda+1)\,\mu(x)\big\}.
\end{equation*}
As $Y$ does not depend on $Z$, $\mu(x,1) = \mu(x)$. Since $1 - \Lambda^{-1} \geq 0$, we have $a + (1-\Lambda^{-1})\min\{p, q\} = \min\{a + (1-\Lambda^{-1})p,\ a + (1-\Lambda^{-1})q\}$, and the second term simplifies as $\mu(x)/\Lambda + (\Lambda-1)(\Lambda+1)\mu(x)/\Lambda = \Lambda\,\mu(x)$, so
\begin{equation*}
    \rho^+(x) = \frac{\mu(x)}{\Lambda} + \left(1 - \frac{1}{\Lambda}\right)\min\big\{1, (\Lambda+1)\,\mu(x)\big\} = \min\left\{1 - \frac{1}{\Lambda} + \frac{\mu(x)}{\Lambda},\ \Lambda\,\mu(x)\right\}.
\end{equation*}
Likewise, the lower bound uses the average of the quantiles below level $1-\eta$,
\begin{equation*}
    \frac{1}{1-\eta}\int_0^{1-\eta} Q_u(x)\,du.
\end{equation*}
On the half-open interval $(0, 1-\eta]$ the integrand equals one for $u > 1-\mu(x)$, that is on the half-open interval $(\min\{1-\eta, 1-\mu(x)\}, 1-\eta]$, which is empty when $\mu(x) \leq \eta$. Its length is
\begin{equation*}
    (1-\eta) - \min\{1-\eta, 1-\mu(x)\} = \max\{0, \mu(x) - \eta\},
\end{equation*}
so the average is $\max\{0, \mu(x) - \eta\}/(1-\eta) = \max\{0, (\Lambda+1)\,\mu(x) - \Lambda\}$, using $\eta/(1-\eta) = \Lambda$. Hence,
\begin{equation*}
    \rho^-(x) = \frac{\mu(x)}{\Lambda} + \left(1 - \frac{1}{\Lambda}\right)\max\big\{0, (\Lambda+1)\,\mu(x) - \Lambda\big\} = \max\left\{\frac{\mu(x)}{\Lambda},\ 1 - \Lambda + \Lambda\,\mu(x)\right\}.
\end{equation*}
At $\Lambda = 1$ both reduce to $\mu(x)$, so the band collapses to the true ATE. But at $\Lambda > 1$ we have no closed form solution for the population band like in the continuous outcomes case, and so it has to be approximated using a large sample.

\section{Extended Simulation Results}
\subsection{Parametric Nuisance Coverage and Excess Widths}

\label{app:causal-coverage}
\begin{figure}[htbp]
  \centering
  \includegraphics[width=\textwidth,height=0.78\textheight,keepaspectratio]{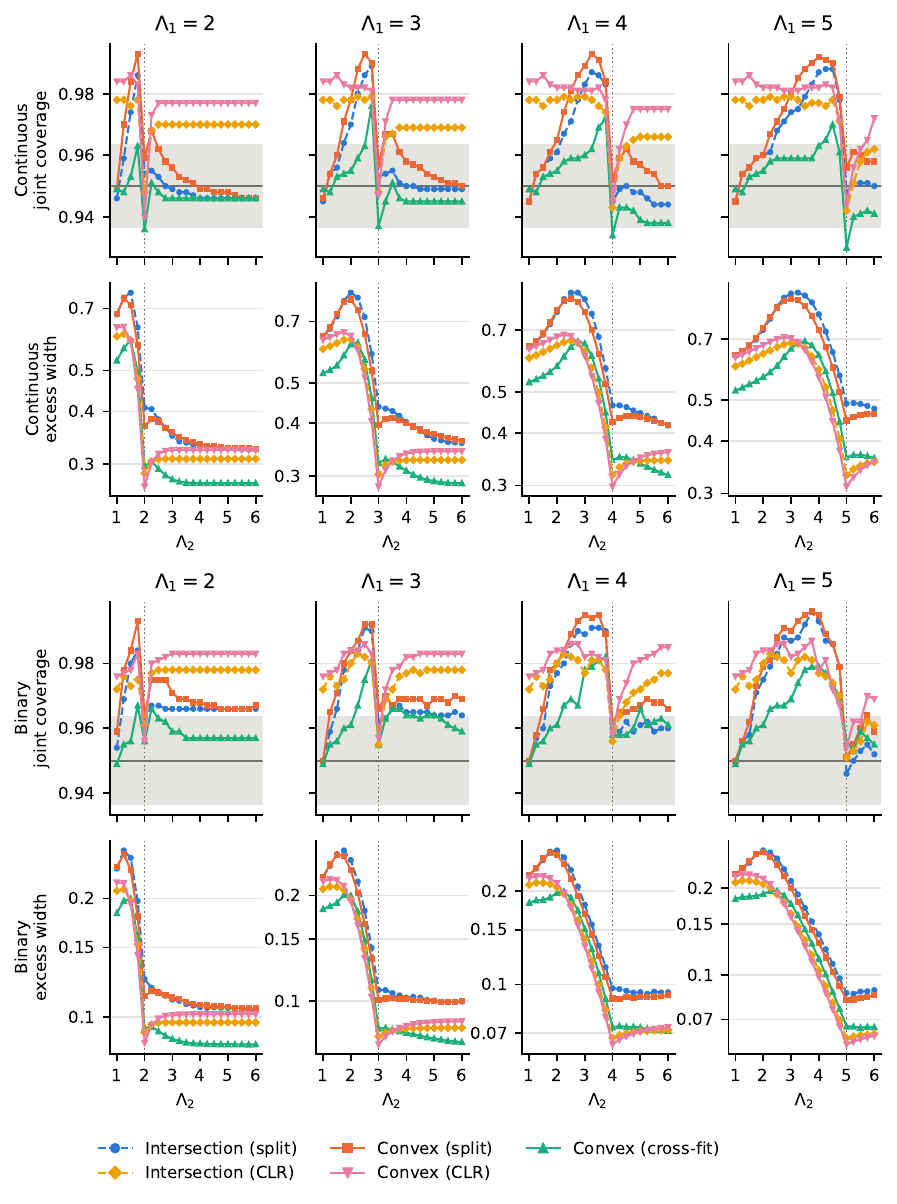}
  \caption{Causal simulation: joint coverage and excess width (log scale) against $\Lambda_2$ at $\Lambda_1 \in \{2, 3, 4, 5\}$ (columns), with parametric nuisances, for the continuous (top two rows) and binary (bottom two rows) outcomes. Excess width is the mean interval width minus the width of $\mathcal{B}_0$. Dashed lines show intersection intervals and solid lines convex intervals; intersection (CLR) is the \v{S}id\'ak-corrected intersection~\eqref{eq:calibrated}. The grey band is the nominal level plus or minus two Monte Carlo standard errors, hollow markers show joint coverage more than two Monte Carlo standard errors below nominal, and the dotted vertical line marks the tie, $\Lambda_2 = \Lambda_1$, at which the two studies' bands coincide.}
  \label{fig:causal-coverage-by-lambda}
\end{figure}

Figure~\ref{fig:causal-coverage-by-lambda} gives the joint coverage and excess width of the CIs in Figure~\ref{fig:causal-excess-by-lambda} at $\Lambda_1 \in \{2, 3, 4, 5\}$.

\subsection{Coverage and Excess Width under AIS}\label{app:AIS}

In the following sections we present results from taking into account the adaptive inequality selection step from \citet{chernozhukov_intersection_2013}

\subsubsection{Toy Simulations}\label{app:toy-AIS}
\begin{figure}[htbp]
  \centering
  \includegraphics{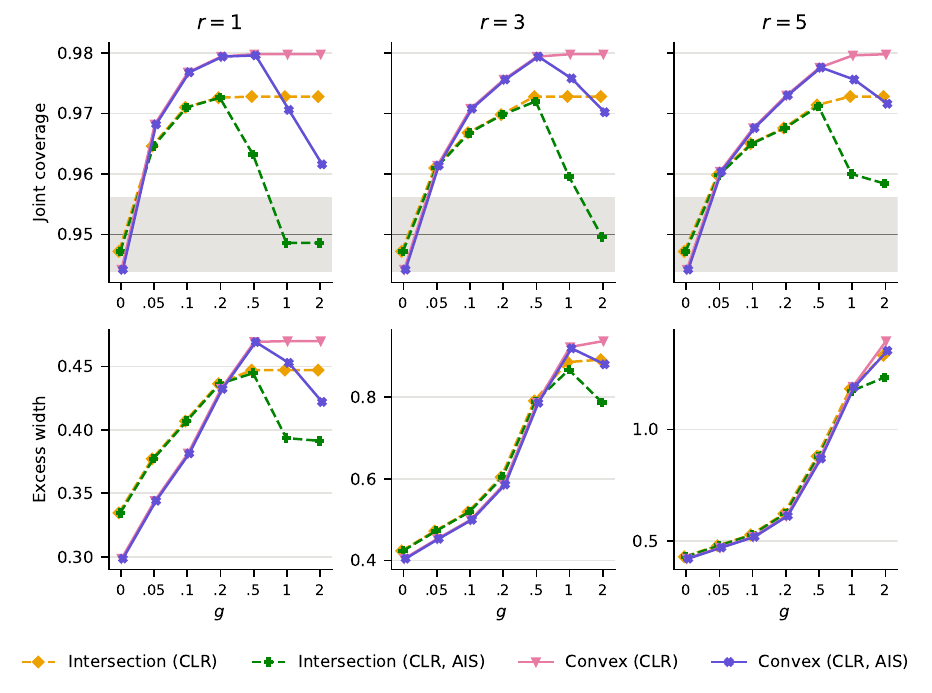}
  \caption{Toy simulation: joint coverage (top) and excess width (bottom) of the intersection (CLR) and convex (CLR) intervals with and without the adaptive inequality selection (AIS) step, against the gap $g = g_L = g_U$ at both ends (not to scale), for $r = 1, 3, 5$ (columns). Excess width is the mean interval width minus the width of $\mathcal{B}_0$. Dashed lines show intersection intervals and solid lines convex intervals; intersection (CLR) is the \v{S}id\'ak-corrected intersection~\eqref{eq:calibrated}. The grey band is the nominal level plus or minus two Monte Carlo standard errors.}
  \label{fig:toy-coverage-excess-ais}
\end{figure}

Figure~\ref{fig:toy-coverage-excess-ais} compares the Intersection (CLR) and Convex (CLR) CIs with and without the adaptive inequality selection (AIS) step in the toy simulation at equal gaps. 

\subsubsection{Causal Simulations}\label{app:causal-AIS}
\begin{figure}[htbp]
  \centering
  \includegraphics[width=\textwidth,height=0.78\textheight,keepaspectratio]{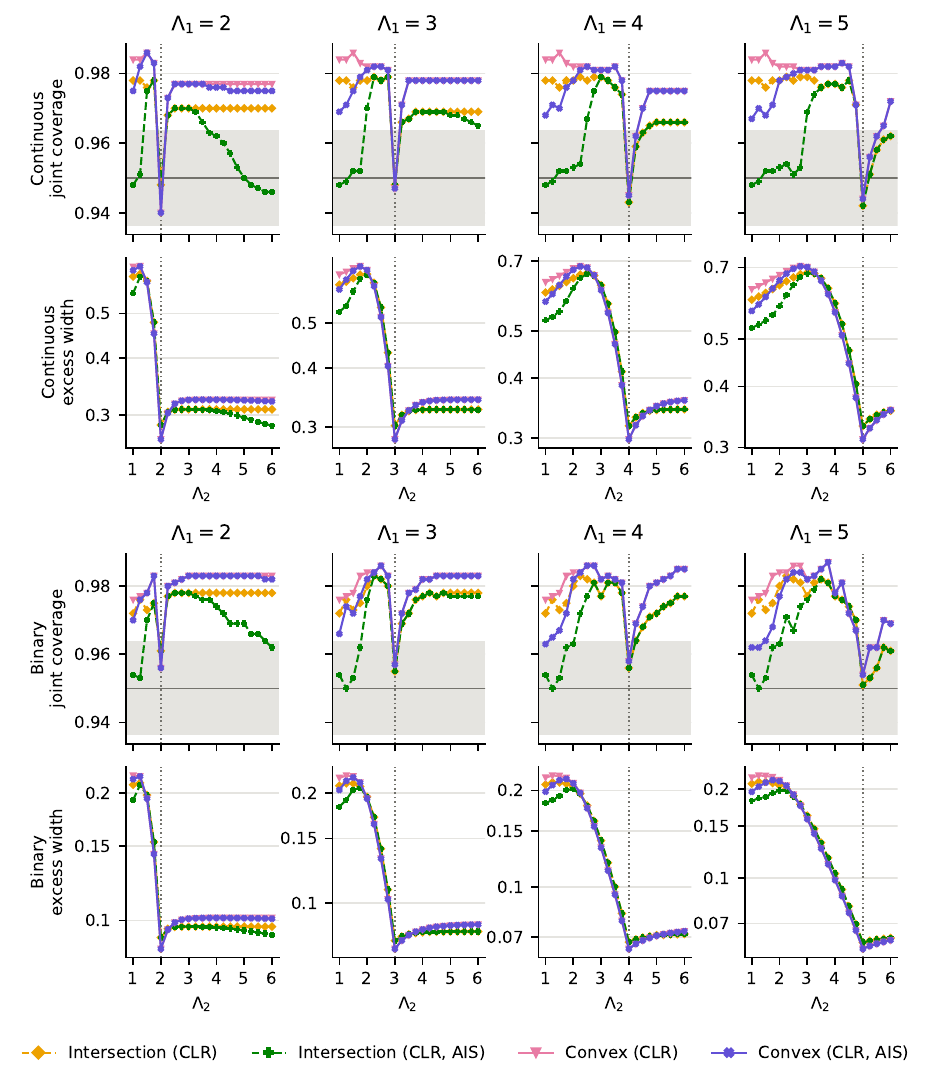}
  \caption{Causal simulation: joint coverage and excess width (log scale) of the intersection (CLR) and convex (CLR) intervals with and without the adaptive inequality selection (AIS) step, against $\Lambda_2$ at $\Lambda_1 \in \{2, 3, 4, 5\}$ (columns), with parametric nuisances, for the continuous (top two rows) and binary (bottom two rows) outcomes. Excess width is the mean interval width minus the width of $\mathcal{B}_0$. Dashed lines show intersection intervals and solid lines convex intervals; intersection (CLR) is the \v{S}id\'ak-corrected intersection~\eqref{eq:calibrated}. The grey band is the nominal level plus or minus two Monte Carlo standard errors, and the dotted vertical line marks the tie, $\Lambda_2 = \Lambda_1$.}
  \label{fig:causal-excess-ais}
\end{figure}

 Figures~\ref{fig:causal-excess-ais} compares the Intersection (CLR) and Convex (CLR) CIs with and without the adaptive inequality selection (AIS) step in causal simulation at $\Lambda_1 \in \{2, 3, 4, 5\}$.

\end{document}